\documentclass[11pt,letterpaper]{article}
\usepackage[margin=1in]{geometry}
\usepackage[T1]{fontenc}

\usepackage{mathpazo,amsmath,amssymb,amsthm,booktabs,tabularx,graphicx,microtype}
\usepackage[font=small,labelfont=bf,labelsep=period]{caption}
\usepackage{xcolor}
\definecolor{ink}{HTML}{15455B}
\usepackage[colorlinks=true,linkcolor=ink,citecolor=ink,urlcolor=ink,bookmarksnumbered=true]{hyperref}
\hypersetup{pdftitle={Functional ANOVA Regression with a Frozen Tabular Foundation Model},pdfauthor={Agus Sudjianto and Aijun Zhang},pdfkeywords={Functional ANOVA, generalized additive models, in-context learning, interpretable machine learning, tabular foundation models}}
\newcommand{\E}{\mathbb E}
\newcommand{\one}{\mathbf 1}
\newcommand{\norm}[1]{\lVert #1\rVert}
\newcommand{\tr}{\operatorname{tr}}
\newcommand{\Var}{\operatorname{Var}}
\newcommand{\Cov}{\operatorname{Cov}}
\newcommand{\A}{\mathsf A}
\newcommand{\J}{\mathsf J}
\newcommand{\Smat}{\mathsf S}
\newcommand{\ip}[2]{\langle #1,#2\rangle}
\newcommand{\op}{\mathrm{op}}
\newcommand{\sref}[1]{Section~\ref{sec:#1}}
\newcommand{\aref}[1]{Appendix~\ref{sec:#1}}
\newtheorem{prop}{Proposition}
\newtheorem{theorem}[prop]{Theorem}
\title{\vspace{-2em}\LARGE\bfseries Functional ANOVA Regression with a\\[3pt] Frozen Tabular Foundation Model}
\author{Agus Sudjianto\\[-1pt]\small KnowlytiX.ai \and Aijun Zhang\\[-1pt]\small StatSoft.org}
\date{}
\begin{document}
\maketitle
\begin{abstract}
We use a frozen tabular foundation model, Kumo Small, to build a regression model whose predictions can be read directly from a set of curves and surfaces. Each call to Kumo uses one or two predictors. Functional analysis of variance separates the main effects from the pairwise interactions under a product reference distribution. The fitted functions give the contribution of each term to an individual score. They also give exact Shapley values and each predictor's share of the fitted score variance. We compare joint estimation of the coefficients with successive fitting of residuals. In simulations with correlated predictors, errors in individual curves often offset one another. Prediction error changed little even when the model assigned too much importance to one predictor and too little to another. Allowing interactions improved predictions of California house values and made little difference to average log loss on the Wisconsin breast cancer data. Unrestricted Kumo had lower average test loss in both applications.
\end{abstract}

\noindent{\small\textbf{Keywords.} Functional ANOVA, generalized additive models, in-context learning, interpretable machine learning, tabular foundation models.\par}

\section{Introduction}\label{sec:intro}

Our aim is to explain how a fitted model arrives at a prediction. Consider a model of median house value. If its prediction rises sharply between two nearby locations, we would like to know which terms produce the change. We can answer that question by building the predictor from curves and surfaces that we can inspect directly.

We use a tabular foundation model (TFM) as a smoother in a generalized additive model \cite{gamclassic} with pairwise interactions \cite{ga2m}. Each call to the pretrained network estimates a function of one or two predictors. We estimate the coefficients jointly or fit successive corrections to the residuals. The resulting model, TFM-fANOVA, is inherently interpretable because the functions we plot are the same functions we add to form its score.

For the housing example we give Kumo Small \cite{kumo} the incomes and house values of a sample of districts and obtain predictions over a grid of incomes. A separate fit uses latitude and longitude. Its surface allows the change in predicted value between two latitudes to vary with longitude.

Once the model includes both the surface and the curves, any function of latitude can be added to the latitude curve and subtracted from the surface without changing a single prediction. Functional analysis of variance (fANOVA) resolves this ambiguity by specifying a reference distribution for each predictor \cite{sobol,purify}. In this example, the latitude curve describes the average trend over a common distribution of longitudes. The interaction describes departures from that trend at particular longitudes.

A similar restriction on interaction order arises in interpretable tree ensembles \cite{trees,gbdt}. A depth-two tree can use several predictors, but any path from root to leaf involves at most two. In TFM-fANOVA the choice of columns in each call limits the interaction order directly. GAMformer \cite{gam} learns to estimate additive functions during pretraining. TabDistill \cite{tabdistill} uses a multivariate TFM to select interactions for a subsequent additive fit. In TFM-fANOVA, we rank pairs by how well the estimated interactions explain the residuals from the additive model.

Sudjianto and Burakov \cite{prior} used shallow CatBoost trees to select pairs and Kumo to fit bivariate corrections. They transferred each correction's marginal trends to the main effects, preserving the fitted score. We remove the marginal trends before ranking the pairs. A surface that consists entirely of two main effects therefore receives a score of zero, however well it predicts the response. We study this procedure for both continuous and binary responses.

Once a model is fitted, we can trace a prediction to its component functions even if the prediction is wrong. We assess predictive accuracy on new observations. In simulations we also know the regression function and can compare its components with the fitted ones under the same reference distribution. We call this \emph{component recovery}. The distinction matters when predictors are correlated, since errors in two curves can offset one another in the sum.

\section{Model and estimation}\label{sec:construction}

\subsection{Functional ANOVA representation}\label{sec:reference}

Let \(P\) denote the joint distribution of the predictors \(X=(X_1,\ldots,X_p)\) and the response \(Y\). For a set \(\mathcal I\) of predictor pairs, the score is
\begin{equation}\label{eq:score}
 F(x)=b+\sum_{j=1}^p f_j(x_j)+\sum_{(j,k)\in\mathcal I} f_{jk}(x_j,x_k).
\end{equation}
For a continuous response, \(F(x)\) estimates \(\E_P[Y\mid X=x]\). For a binary response, \(F(x)\) estimates the conditional log odds and the predicted probability is \(\sigma(F(x))\), where \(\sigma(t)=(1+e^{-t})^{-1}\).

Let \(Q_j\) be a reference distribution for \(X_j\). Under the product distribution \(Q=\bigotimes_j Q_j\), the predictors vary independently. We use \(Q\) to define the main effects and interactions, and \(P\) to evaluate prediction risk. The predictors may be dependent under \(P\).

Write \(M_j h\) for the average of \(h\) over \(x_j\) under \(Q_j\), with its other arguments held fixed. A main effect has mean zero under its reference distribution. An interaction must average to zero over either predictor at every fixed value of the other. For a fitted surface \(h\), subtracting both marginal averages removes the overall mean twice. Adding it back once gives the interaction
\begin{equation}\label{eq:pure}
 C_{\{j,k\}}h=h-M_jh-M_kh+M_jM_kh .
\end{equation}
This projection is known as purification \cite{purify}. For a singleton or pair \(A\), write \(C_A=\prod_{j\in A}(I-M_j)\) and let \(f_A\) denote the corresponding term of \eqref{eq:score}. The centering conditions are \(M_j f_A=0\) for every \(j\in A\).

\begin{theorem}[Uniqueness under a product reference]\label{prop:unique}
Suppose the terms in \eqref{eq:score} are square-integrable under \(Q\) and satisfy the centering constraints above. The decomposition is unique up to equality \(Q\)-almost everywhere. With absent interactions set to zero,
\begin{align*}
 b&=\E_Q F, \qquad f_j=\E_Q[F\mid X_j]-b,\\
 f_{jk}&=\E_Q[F\mid X_j,X_k]-b-f_j-f_k .
\end{align*}
Moreover, \(\Var_Q(F)=\sum_A \norm{f_A}_Q^2\), where \(\norm h_Q^2=\int h^2\,dQ\).
\end{theorem}
\begin{proof}
Integration over the complement of \(A\) eliminates every term involving a variable outside \(A\). Taking \(A\) successively to be the empty set, a singleton and a pair gives the displayed identities. Any two distinct terms are orthogonal because their product integrates to zero over a variable belonging to only one of the terms.
\end{proof}

Theorem~\ref{prop:unique} fixes the decomposition of a given score \(F\) under \(Q\). It leaves open how well the data determine \(F\) where observations are scarce. The theorem averages the fitted score under \(Q\), whereas a marginal regression averages the response under \(P\).

For example, let \(X_1,X_2\) be jointly Gaussian with standard normal marginals and correlation \(0<\rho<1\). If \(Y=X_1+X_2\), then \(\E[Y\mid X_j]=(1+\rho)X_j\). Joint estimation can correct the scale of both curves by assigning each the coefficient \(1/(1+\rho)\). If \(Y=X_1-\rho X_2\), then \(\E[Y\mid X_2]=0\). No coefficient on this flat curve can recover the term \(-\rho X_2\). Appendix~\ref{sec:oracle} gives the recovery result for independent predictors.

\subsection{Estimation of component functions}\label{sec:component}

Kumo makes predictions from labeled examples supplied at the time of prediction, a procedure known as in-context learning. We divide the development data into a context sample \(D\), a fitting sample \(V\) and a validation sample \(U\) (Table~\ref{tab:split}). Kumo uses \(D\) to estimate the initial curves and surfaces. Estimating the coefficients on \(V\) keeps each response in that sample out of its own initial Kumo prediction. We use \(U\) for model selection and a separate test sample for evaluation.

\begin{table}[htbp]
\centering\small
\caption{Sample allocation in the six-predictor simulations. The test sample contains an additional 1,024 observations.}\label{tab:split}
\begin{tabularx}{\linewidth}{@{}l r X@{}}
\toprule
Sample & Size & Role in estimation\\
\midrule
Context \(D\) & 250 & Component functions and reference distributions\\
Fitting \(V\) & 150 & Interaction ranking, intercept, coefficients and step sizes\\
Validation \(U\) & 100 & Choice of estimator, penalty, interaction count and stopping point\\
\bottomrule
\end{tabularx}
\end{table}

For each predictor \(j\), we use its empirical distribution in \(D\) as \(Q_j\). The grid has knots at 24 empirical quantiles, with repeated values merged. A pair uses every combination of the two sets of knots. For a term \(A\), write \(G_A\) for this grid, \(X_{D,A}\) for the corresponding context columns and \(t_D\) for the responses supplied to Kumo. With pretrained weights \(\omega\), the table of predictions is
\begin{equation}\label{eq:operator}
 H_A=\mathcal K_\omega\big((X_{D,A},t_D),G_A\big).
\end{equation}
Initially \(t_D=Y_D\). For the residual fits in \sref{boost}, \(t_D\) changes after each update. Freezing \(\omega\) still allows the smoothing rule to adapt to the responses \cite{multitask}. In univariate Kumo fits, for example, the effect of perturbing one response depends on the original response vector \cite{oned}.

We fix preprocessing, the random seed and the batch of grid points. Following MoDeVa-TFM \cite{modeva}, we interpolate linearly along a curve and bilinearly across a surface. Outside the grid we use the nearest endpoint in each coordinate. The resulting function depends only on \(x_A\).

Centering must account for this interpolation. A context observation halfway between two knots contributes half its mass to each. Assigning equal weight to every knot would generally change the reference distribution. With the weights derived in \aref{grid}, each interaction has zero marginal means even between knots.

\subsection{Joint estimation of the coefficients}\label{sec:fit}

We consider two ways to obtain candidate functions from Kumo. The first uses one scalar prediction at each grid point. In regression we average Kumo's 999 predicted quantiles to approximate its predictive mean. For binary responses we clip the predicted probability to \([10^{-6},1-10^{-6}]\) and take log odds. We apply \(C_A\) to the resulting table in either case. Even under independence, averaging probabilities and then taking log odds generally gives a different result from averaging log odds.

A coefficient on a single function can change its scale or sign. To allow changes in shape, the second approach uses the 1,024 inputs to Kumo's final linear layer. Each hidden feature supplies a function on the grid. We apply \(C_A\) to each function, arrange the values in a matrix with grid points in rows and features in columns, and retain up to 16 directions by randomized singular value decomposition. Either collection of purified functions defines a dictionary.

Let \(h_A(x_A)\) collect the dictionary functions for term \(A\). Although these functions are centered under \(Q\), their means on \(V\) need not vanish. Let \(\mu_A\) be their mean vector on \(V\) and \(s_A^2\) the sum of their sample variances, computed with divisor \(m=|V|\). We omit terms with \(s_A<10^{-12}\) and scale the remaining functions by \(z_A=(h_A-\mu_A)/s_A\). We estimate the coefficients by minimizing
\begin{equation}\label{eq:objective}
 \frac1m\sum_{i\in V}\ell\left(y_i,\alpha+\sum_A w_A^\top z_A(x_{i,A})\right)
 +\frac{\lambda}{2}\sum_A\norm{w_A}_2^2
\end{equation}
over \(\alpha,w\). The loss \(\ell\) is half the squared error or the logistic loss. The intercept carries no penalty. Substituting for \(z_A\) gives the terms on the original reference scale,
\begin{equation}\label{eq:export}
 b=\widehat\alpha-\sum_A \widehat w_A^\top\mu_A/s_A,\qquad
 f_A(x_A)=\widehat w_A^\top h_A(x_A)/s_A .
\end{equation}
The intercept absorbs the adjustment for centering on \(V\). Regardless of the number of hidden features, the fitted model stores a single table per term. With squared loss, \eqref{eq:objective} is equivalent to kernel ridge regression with an additive kernel (\aref{dictionary}).

\subsection{Interaction selection}\label{sec:selection}

A large interaction can leave both marginal regressions flat. For example, if \(X_1\) and \(X_2\) independently take values \(-1\) and \(1\) with equal probability, then \(Y=X_1X_2\) has conditional mean zero given either predictor alone. We therefore consider all pairs of nonconstant predictors.

We first fit the scalar main effects with \(\lambda=0.01\). On \(V\), the residual is \(r=y-F\) for regression and \(r=y-\sigma(F)\) for classification. For each pair we evaluate its purified scalar surface on \(V\) and subtract its sample mean to obtain the vector \(d\). We rank pairs by
\begin{equation}\label{eq:rank}
 R(d)=\frac{\ip{r}{d}_m^2}{\norm{d}_m^2},\qquad
 \ip{v}{w}_m=m^{-1}v^\top w ,
\end{equation}
where \(\norm d_m^2=\ip{d}{d}_m\) and \(R(0)=0\). For regression, \(R(d)\) is the reduction in mean squared error from adding an unpenalized multiple of \(d\) with all other coefficients fixed.

Both joint fits and the boosting procedure in \sref{boost} use this ranking. We keep up to three pairs with the highest positive scores. For each dictionary, we fit the main effects alone and then add pairs in rank order, re-estimating all coefficients at each stage. Validation loss determines the number of pairs and the penalty. Since pairs can explain overlapping portions of the residual variation, the best subset may lie outside this sequence. Appendix~\ref{sec:stability} examines the use of \(V\) for both ranking and estimation.

\subsection{Gradient boosting with Kumo}\label{sec:boost}

In the Gaussian example of \sref{reference}, the marginal regression on \(X_2\) is flat when \(Y=X_1-\rho X_2\). After fitting the population regression on \(X_1\), the residual is \(\rho^2 X_1-\rho X_2\). Its conditional mean given \(X_2\) is \(-\rho(1-\rho^2)X_2\). A second fit can therefore detect a slope that was absent from the original marginal regression.

Our third estimator uses this idea in gradient boosting \cite{friedman}. We initialize \(F\) at the mean response on \(V\) or the log odds of the event rate on \(V\). Before each update we compute the negative loss derivative \(r_i=y_i-F(x_i)\) or \(r_i=y_i-\sigma(F(x_i))\). For both outcomes, the Kumo regressor fits \(r_D\) on \(X_{D,A}\). Purification gives a proposed correction \(d_A\) to the current term \(f_A\). We estimate its coefficient on \(V\), add the scaled correction to \(f_A\) and refit the intercept. Thus later residuals on \(D\) depend on earlier estimates from \(V\).

\begin{prop}[Decrease in fitting loss]\label{prop:step}
Let \(L_V\) be the average loss on \(V\). Assume that the second derivative of loss in the score is bounded above by \(M>0\). Put \(d=d_A(X_{V,A})\) and \(a=\ip{r_V}{d}_m\). If \(\norm{d}_m>0\) and \(0<\nu\le1\), then
\[
 t=\frac{\nu a}{M\norm{d}_m^2}
 \quad\Longrightarrow\quad
 L_V(F)-L_V(F+t d_A)\ \ge\
 \frac{\nu(2-\nu)a^2}{2M\norm{d}_m^2}.
\]
\end{prop}
\begin{proof}
Taylor's inequality bounds the change in loss by \(-ta+Mt^2\norm{d}_m^2/2\). Substitution of the stated step size gives the inequality. Subsequent minimization over the intercept cannot increase the loss.
\end{proof}

We set \(M=1\) for half squared error, \(M=1/4\) for logistic loss and \(\nu=0.5\), skipping directions of negligible length. For a binary response, a step with \(\nu=1\) along the centered surface in \sref{selection} would reduce the fitting loss by at least \(R(d)/(2M)\). This motivates the same ranking for both losses.

We made two passes over the main effects in column order. If any pairs qualified, two further passes covered those pairs in rank order followed by the main effects. Validation loss determined the choice among the fits after each pass and the two joint estimators. We repeated the comparison using only fits without interactions.

In the separate experiment of \sref{dependence}, we used backfitting \cite{buja}. Each update replaces a term by fitting the partial residual obtained after subtracting all other terms from the centered response. This replacement falls outside Proposition~\ref{prop:step}. Appendix~\ref{sec:back} gives the backfitting equations and the local sensitivity of their solution to changes in the responses.

\section{Simulation study}\label{sec:results}

\subsection{Design}

Let \(Z\) be a centered Gaussian vector with unit variances and correlations \(\rho^{|j-k|}\). We generated six uniform predictors on \([-1,1]\) by setting \(X_j=2\Phi(Z_j)-1\), where \(\Phi\) is the standard normal distribution function. The signal was
\[
 g(X)=a(X_1)+b_2(X_2)+c(X_3)+
 \kappa\{a(X_4)c(X_5)+b_2(X_2)a(X_6)/2\},
\]
where \(a(u)=\sqrt2\sin(\pi u)\), \(b_2(u)=\sqrt5(3u^2-1)/2\) and \(c(u)=\sqrt3u\). All three functions have mean zero and unit variance under the uniform distribution. For \(\kappa=1\) and independent predictors, the second interaction has one quarter of the variance of the first.

We studied two additive regressions (\(\kappa=0\)), one with independent predictors (\(\rho=0\)) and one with strong dependence (\(\rho=0.9\)). A third regression included both interactions (\(\kappa=1\), \(\rho=0.5\)). We scaled \(g\) to unit standard deviation in each setting and added independent Gaussian noise with standard deviation \(0.5\). For the binary response we used the third setting, with log odds equal to twice the scaled signal plus an intercept chosen to give a marginal event probability of \(0.20\).

In each setting we drew ten independent samples, each with 500 development and 1,024 test observations. All fifteen pairs were eligible. Within each replicate, all methods used the same test sample. The comparison models used all development observations. They included a cubic spline additive model, an explainable boosting machine (EBM), CatBoost and unrestricted Kumo (\aref{design}).

\subsection{Prediction error}

When the regression contained interactions, allowing pairs reduced test root mean squared error (RMSE) in all ten replicates. Mean RMSE fell from \(0.771\) to \(0.650\) (Table~\ref{tab:simulation}). The mean paired difference was \(-0.121\), with a 95\% \(t\) interval of \([-0.141,-0.100]\). Using boosting in every replicate gave a slightly lower mean RMSE of \(0.644\). EBM with interactions and unrestricted Kumo gave the lowest errors in this setting.

\begin{table}[htbp]
\centering\small
\caption{Mean test loss across ten replicates. The three regression columns report RMSE and the binary column reports log loss. The first three methods allow interactions. The two TFM-fANOVA rows use validation to choose among these methods with the stated restriction.}\label{tab:simulation}
\begin{tabular}{@{}lrrrr@{}}
\toprule
&\multicolumn{2}{c}{Additive regression}&\multicolumn{2}{c}{Two interactions}\\
\cmidrule(lr){2-3}\cmidrule(l){4-5}
Method & Independent & Dependent & Regression & Binary\\
\midrule
Scalar predictions & 0.569 & 0.564 & 0.691 & 0.405\\
Hidden features & 0.575 & 0.563 & 0.685 & 0.403\\
Gradient boosting & 0.558 & 0.554 & 0.644 & 0.403\\
TFM-fANOVA, main effects only & 0.568 & 0.561 & 0.771 & 0.407\\
TFM-fANOVA, pairs allowed & 0.565 & 0.560 & 0.650 & 0.404\\
\midrule
Spline additive model & 0.523 & 0.519 & 0.719 & 0.386\\
EBM, main effects only & 0.528 & 0.532 & 0.721 & 0.388\\
EBM, three pairs & 0.526 & 0.527 & 0.575 & 0.376\\
CatBoost & 0.564 & 0.553 & 0.602 & 0.380\\
Unrestricted Kumo & 0.518 & 0.520 & 0.580 & 0.382\\
\bottomrule
\end{tabular}
\end{table}

For the binary response, allowing pairs reduced test log loss in five replicates. The mean difference was \(-0.003\), with a 95\% interval of \([-0.015,0.009]\). Both intervals use the ten paired differences within a setting, without adjustment for multiple comparisons. In the two additive regressions, allowing pairs changed mean RMSE by less than \(0.003\).

In a separate experiment we specified the two true pairs in advance. A Gaussian kernel smoother gave lower test error than scalar Kumo in all 20 samples when we estimated the coefficients in the same way. After normalization by the development response variance, mean squared error averaged \(0.386\) for scalar Kumo and \(0.343\) for the kernel smoother. Using Kumo to fit successive residuals reduced this ratio to \(0.338\) (\aref{known}).

\subsection{Interaction selection and component error}\label{sec:example}

In the regression with interactions, the stronger pair \((4,5)\) ranked first in every replicate and entered every final model. The weaker pair \((2,6)\) ranked among the top three in five replicates and entered the model in all five. The initial ranking thus accounted for every omission of the weaker pair. Only one model contained exactly the two true interactions. For the binary response, six models retained \((4,5)\) and none retained \((2,6)\).

\begin{figure}[htbp]
\centering
\includegraphics[width=\linewidth]{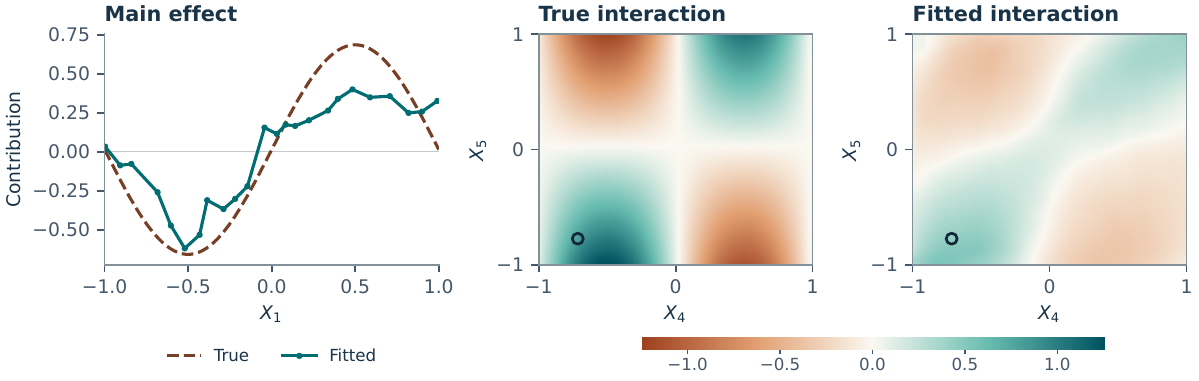}
\caption{Main effect of \(X_1\) and interaction between \(X_4\) and \(X_5\) in the first regression sample with interactions. The true and fitted functions use the same empirical reference. The two surfaces share a color scale. Circles mark the first test observation.}\label{fig:effects}
\end{figure}

Selecting the correct pair did not ensure that the model recovered the magnitude of its effect. At the point marked in Figure~\ref{fig:effects}, \(x_4=-0.715\) and \(x_5=-0.773\), the fitted interaction contributed \(0.436\) to the conditional mean. The true contribution was \(0.784\). In this sample the weaker pair ranked eleventh. Both additional pairs that entered the fit involved \(X_5\).

We decomposed the true and fitted scores under the same product of empirical context marginals \(Q\). By orthogonality, their squared distance equals the sum of the component errors (\aref{oracle}). An omitted pair contributes the variance of its true surface, a spurious pair the variance of its fitted surface.

\begin{table}[htbp]
\centering\small
\caption{Mean squared errors under \(Q\) for TFM-fANOVA with pairs allowed, in squared response units or squared log odds. Retained and omitted pairs are true interactions. Totals use unrounded values.}\label{tab:error}
\begin{tabular}{@{}lrrrrrr@{}}
\toprule
& & &\multicolumn{3}{c}{Interactions}&\\
\cmidrule(lr){4-6}
Setting & Intercept & Main effects & Retained & Omitted & Spurious & Total\\
\midrule
Independent additive & 0.002 & 0.061 & 0.000 & 0.000 & 0.005 & 0.067\\
Dependent additive & 0.004 & 0.324 & 0.000 & 0.000 & 0.034 & 0.362\\
Regression with pairs & 0.005 & 0.121 & 0.063 & 0.027 & 0.007 & 0.224\\
Binary with pairs & 0.458 & 1.366 & 0.178 & 0.571 & 0.103 & 2.675\\
\bottomrule
\end{tabular}
\end{table}

In each additive setting, seven fits included spurious pairs. Most of the squared error came from the main effects (Table~\ref{tab:error}). As \(\rho\) rose from 0 to 0.9, their combined error rose from \(0.061\) to \(0.324\). Yet mean test RMSE fell from \(0.565\) to \(0.560\). Component error measures recovery under \(Q\), whereas test RMSE measures prediction of noisy responses under \(P\).

\subsection{Cancellation of errors under dependence}\label{sec:dependence}

To measure how much errors in two curves can offset each other, we evaluated each fitted model under several joint distributions with identical marginals. Let \(e_0\) be the intercept error and \(e_j(X_j)\) the fitted minus the true main effect in an additive regression with two predictors. For joint distributions \(P_1,P_2\) with the same marginals,
\begin{equation}\label{eq:covchange}
 \E_{P_1}(e_0+e_1+e_2)^2-\E_{P_2}(e_0+e_1+e_2)^2
 =2\{\Cov_{P_1}(e_1,e_2)-\Cov_{P_2}(e_1,e_2)\}.
\end{equation}
Expanding the squares leaves only the cross term, since each error has the same marginal distribution under \(P_1\) and \(P_2\). If \(P_2\) is the product of the marginals, its covariance term vanishes. The increase in squared error on moving from \(P_1\) to independence is then \(-2\Cov_{P_1}(e_1,e_2)\).

We fitted two curves by Kumo backfitting to samples of 50 observations with conditional mean \(\sin(\pi X_1)+\sqrt{1.5}\,X_2\). For each training value of \(\rho\), we generated 50 samples and evaluated each fit on new observations with latent correlations \(\rho\), \(0\) and \(-\rho\). Of the 300 fits, 237 met the convergence criterion within 100 sweeps. Table~\ref{tab:shift} includes the final estimates from all 300 fits (\aref{checks}).

\begin{table}[htbp]
\centering\small
\caption{Mean squared error relative to the true conditional mean, using 20,000 test observations per fit. We averaged over all 50 fits at each training correlation. The last column gives the median over the same fits under independence.}\label{tab:shift}
\begin{tabular}{@{}rrrrrr@{}}
\toprule
& &\multicolumn{3}{c}{Latent test correlation}\\
\cmidrule(lr){3-5}
Training \(\rho\)& Converged & \(\rho\) & \(0\) & \(-\rho\) & Median at \(0\)\\
\midrule
0 & 46/50 & 0.098 & 0.098 & 0.098 & 0.092\\
0.5 & 47/50 & 0.116 & 0.129 & 0.138 & 0.095\\
0.9 & 37/50 & 0.210 & 0.951 & 1.358 & 0.250\\
0.95 & 31/50 & 0.109 & 0.572 & 0.994 & 0.418\\
0.99 & 39/50 & 0.076 & 1.065 & 1.941 & 1.037\\
0.999 & 37/50 & 0.066 & 4.068 & 6.874 & 1.084\\
\bottomrule
\end{tabular}
\end{table}

At \(\rho=0.99\), mean squared error rose from \(0.076\) to \(1.065\) under independence and to \(1.941\) when we reversed the correlation. Every fit lost accuracy under independence, including all 39 that converged. At \(\rho=0.999\), a few large errors raised the mean under independence to \(4.068\), compared with a median of \(1.084\).

For a direct check of \eqref{eq:covchange} at \(\rho=0.99\), we used the test sample with the training correlation for each fit. The product of the two empirical marginals gives equal weight to every possible pairing of the observed \(X_1\) and \(X_2\) values. The covariance of the two errors was negative in all 50 fits. Removing it increased mean squared error by \(0.9902\), from \(0.0763\) to \(1.0665\). The independent column of Table~\ref{tab:shift} gives a slightly different value, \(1.065\), because the empirical marginals also vary in a new sample.

\newpage
\section{Applications}\label{sec:bench}

We used California Housing \cite{housing} to predict median house values and the Wisconsin Diagnostic Breast Cancer data \cite{wdbc} for binary classification. We drew three splits per data set. Each housing split contained 1,000 development and 1,024 test observations. Each stratified Wisconsin split contained 455 development and 114 test observations. Because the splits overlap, we report their average losses as descriptive summaries (Table~\ref{tab:real}).

\begin{table}[htbp]
\centering\small
\caption{Average test loss over three splits of each data set. Housing RMSE is in units of \$100,000. The Wisconsin outcome is binary.}\label{tab:real}
\begin{tabular}{@{}lrr@{}}
\toprule
Method & Housing RMSE & Wisconsin log loss\\
\midrule
TFM-fANOVA, main effects only & 0.6514 & 0.1135\\
TFM-fANOVA, pairs allowed & 0.5729 & 0.1174\\
Spline additive model & 0.6816 & 0.1138\\
EBM, main effects only & 0.6292 & 0.1063\\
EBM, three pairs & 0.5725 & 0.1140\\
CatBoost & 0.5552 & 0.1172\\
Unrestricted Kumo & 0.4643 & 0.0819\\
\bottomrule
\end{tabular}
\end{table}

In California, allowing interactions reduced test RMSE on all three splits. Mean RMSE fell from about \$65,140 to \$57,290. EBM with three interactions gave a similar mean RMSE of \$57,250. On the Wisconsin data, TFM-fANOVA with main effects alone had slightly lower mean log loss than the version that allowed interactions. Unrestricted Kumo gave the lowest average loss on both data sets. It used all predictors jointly and roughly twice as many context observations per fit. The comparison therefore cannot isolate the cost of restricting the interaction order.

\subsection{Spatial variation in California house values}\label{sec:housing}

\begin{figure}[htbp]
\centering
\includegraphics[width=\linewidth]{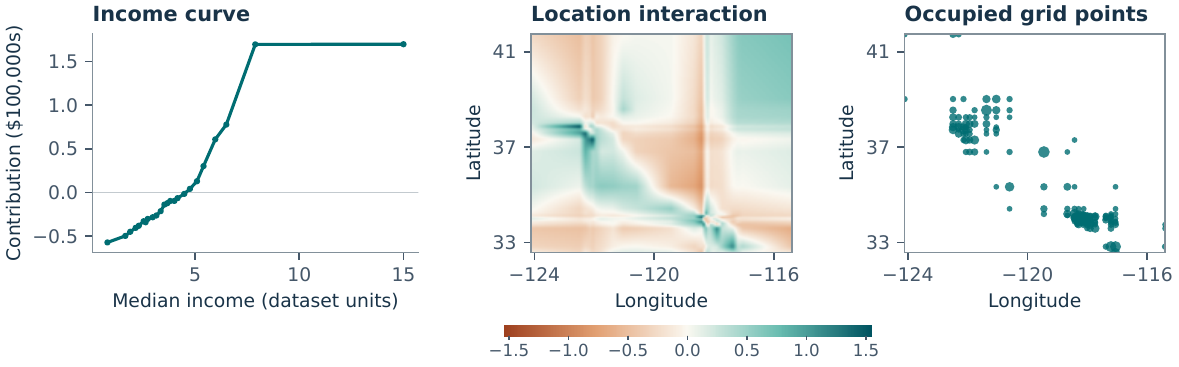}
\caption{Income and location effects for California Housing, in units of \$100,000. The central panel shows the interaction after removal of the two main effects. Dot area in the right panel indicates the number of context observations assigned to the nearest grid point.}\label{fig:map}
\end{figure}

All three housing models included the interaction between latitude and longitude. In the first split, the lowest validation error came from the joint fit to hidden features. It also included an interaction between latitude and population. Mean squared validation error was \(0.333\), compared with \(0.420\) for the additive fit to hidden features. Under \(Q\), the income curve accounted for 51.48\% of the fitted score variance and the spatial interaction for 21.16\% (Figure~\ref{fig:map}).

These shares describe a population in which all predictors vary independently. The right panel of Figure~\ref{fig:map} shows how far that assumption departs from the geography of California. Assigning each district in the context sample to its nearest grid point left only 162 of 576 points occupied. Parts of the map lie offshore. The income curve also warrants caution. The nearly flat segment from 7.9 to 15.0 on the recorded income scale joins the final two knots. The fit cannot reveal any curvature within that interval.

\subsection{Contributions to predicted house value}

For the first test district, the intercept was \(2.0076\), the eight main effects summed to \(-0.5813\) and the two interactions summed to \(-0.1401\). The resulting prediction was \(1.2862\), or about \$128,620. Income entered only through its main effect. Raising income from 4 to 5 on the recorded scale changed that term from \(-0.0967\) to \(0.1059\), increasing the prediction by about \$20,260 regardless of the other predictors.

Latitude entered three terms. Changing it from \(34.13\) to \(34.08\) at longitude \(-117.90\), with all other predictors fixed, raised the latitude curve by \$6,798. The interaction with longitude added \$4,591 and the interaction with population subtracted \$8,010. The predicted value therefore rose by \$3,379 (Table~\ref{tab:latitude}).

\begin{table}[htbp]
\centering\small
\caption{Contributions to predicted median house value at two latitudes, in units of \$100,000. Longitude and all other covariates are fixed at the values for the first test district. Differences are computed before rounding.}\label{tab:latitude}
\begin{tabular}{@{}lrrr@{}}
\toprule
Term & At \(34.13\) & At \(34.08\) & Change\\
\midrule
Latitude & 0.07976 & 0.14774 & 0.06798\\
Latitude and longitude & $-0.14472$ & $-0.09881$ & 0.04591\\
Population and latitude & 0.00464 & $-0.07546$ & $-0.08010$\\
\midrule
Sum & $-0.06032$ & $-0.02653$ & 0.03379\\
\bottomrule
\end{tabular}
\end{table}

The change of \$3,379 includes the full change in each interaction. Allocating the original prediction among the eight predictors requires a different calculation because each interaction belongs to two predictors.

\subsection{Variable importance and Shapley values}\label{sec:importance}

For a district with predictors \(x\), the interventional Shapley value under \(Q\) assigns each predictor its main effect and half of each interaction it shares \cite{hiabu}. Write \(N(j)\) for the predictors that interact with \(j\), and use \(f_{jk}\) for the interaction regardless of the order of the two indices. Then
\begin{equation}\label{eq:shapley}
 \Phi_j(x)=f_j(x_j)+\frac12\sum_{k\in N(j)} f_{jk}(x_j,x_k),
 \qquad \sum_j\Phi_j(x)=F(x)-b .
\end{equation}
For the original district in Table~\ref{tab:latitude}, latitude receives \(0.07976+(-0.14472+0.00464)/2\), or about \$972. Its share of the spatial interaction offsets most of its positive main effect. Summing the eight Shapley values gives the difference between the prediction and the intercept, about \(-\$72{,}137\). For a binary response the same calculation allocates the fitted log odds relative to the intercept.

\newpage
We measure global importance by each predictor's share of the fitted score variance under \(Q\). Let \(V_A=\Var_Q\{f_A(X_A)\}\) and \(V_F=\Var_Q\{F(X)\}>0\). The first-order Sobol' index counts only the main effect \cite{sobol}. The total index includes every interaction involving the predictor, so the sum of the total indices counts each interaction twice. The Shapley effect assigns half of each pair's variance to each member \cite{owen}. For a pairwise model,
\begin{equation}\label{eq:globalshapley}
 S_j=\frac{V_j}{V_F},\qquad
 S_j^{\rm tot}=\frac{V_j+\sum_{k\in N(j)}V_{jk}}{V_F},\qquad
 \mathrm{Sh}_j=\frac{S_j+S_j^{\rm tot}}{2}.
\end{equation}
The Shapley effects sum to one. The local and global allocations are linked by
\begin{equation}\label{eq:shapcov}
 \mathrm{Sh}_j=\frac{\Cov_Q\{\Phi_j(X),F(X)\}}{V_F}.
\end{equation}
We compute both quantities exactly from the saved curves, surfaces and reference marginals (\aref{attribution}). This requires no further calls to Kumo and no sampling of predictor orderings.

\begin{table}[htbp]
\centering\small
\caption{Variable importance in the first California Housing fit. The first three numeric columns give percentages of fitted score variance under \(Q\). The last column allocates the difference between the prediction and the intercept for the first test district, in dollars. Values are rounded after calculation.}\label{tab:importance}
\begin{tabular}{@{}lrrrr@{}}
\toprule
 & \multicolumn{3}{c}{Global importance (\%)} & \multicolumn{1}{c}{Local value}\\
\cmidrule(lr){2-4}
Predictor & Main effect & Total & Shapley effect & Shapley (\$)\\
\midrule
Median income & 51.48 & 51.48 & 51.48 & \(-32{,}679\)\\
Longitude & 8.71 & 29.87 & 19.29 & \(5{,}641\)\\
Latitude & 3.45 & 26.68 & 15.07 & \(972\)\\
Average occupancy & 5.54 & 5.54 & 5.54 & \(-18{,}910\)\\
House age & 3.42 & 3.42 & 3.42 & \(-18{,}272\)\\
Average rooms & 2.92 & 2.92 & 2.92 & \(-6{,}084\)\\
Population & 0.68 & 2.75 & 1.71 & \(2{,}920\)\\
Average bedrooms & 0.57 & 0.57 & 0.57 & \(-5{,}725\)\\
\bottomrule
\end{tabular}
\end{table}

Latitude ranks below average occupancy by its main effect alone and above it by its Shapley effect (Table~\ref{tab:importance}). The two interactions account for most of its 15.07\% share. All three measures agree for income because it enters only through its main effect. These shares describe variation in predicted values under \(Q\).

\paragraph{Recovery of variable importance in the simulations.}
The shares in Table~\ref{tab:importance} describe how the fitted model uses its predictors. In the simulations we can also calculate the shares of the true regression. We applied \eqref{eq:globalshapley} to both scores under the same \(Q\), using log odds for the binary response. We averaged the absolute differences over the six predictors and then over ten samples.

In the additive regressions, the mean error rose from 1.95 percentage points at \(\rho=0\) to 9.15 at \(\rho=0.9\), even as test RMSE fell from 0.565 to 0.560. At the higher correlation, \(X_1\) received 52.0\% of the fitted variance on average, compared with a true share of 32.9\%. For \(X_3\) the corresponding shares were 12.1\% and 32.9\%. With interactions, the mean absolute error was 3.77 percentage points for regression and 9.02 for the binary response.

\newpage
\subsection{Interaction selection in the Wisconsin data}

No pair recurred across the three Wisconsin splits. In the first, validation selected three interactions and test log loss rose from \(0.1072\) for the additive fit to \(0.1223\). In the second, it selected one interaction and test log loss fell from \(0.0540\) to \(0.0506\). In the third, both procedures selected the same additive model. The average difference in Table~\ref{tab:real} reflects these opposing changes.

\section{Discussion}\label{sec:conclusion}

In the housing example, the latitude curve alone would have suggested a rise of \$6,798. The fitted model predicted a rise of \$3,379. We can account for the difference exactly by inspecting the two surfaces that involve latitude. This calculation explains how the model uses location. Whether the predicted change agrees with the pattern in observed house values requires data on comparable districts.

The relative performance of Kumo and a Gaussian kernel smoother depended on how we fitted the component functions. With the true pairs supplied and the same joint estimation procedure, the kernel smoother outperformed scalar Kumo in every replicate. Fitting Kumo to residuals produced a small advantage over the joint kernel fit on average. Because this second comparison changes both the smoother and the fitting procedure, the difference cannot be attributed to pretraining alone.

In the regression simulations, the weaker pair entered the final model whenever it ranked among the first three. Increasing the number of pairs considered at validation might improve recovery, although the additive simulations give reason for caution. Even with the limit of three, seven of ten fits in each additive setting retained at least one spurious interaction. The initial search itself grows quadratically with the number of predictors. The Wisconsin analysis required 435 bivariate fits for 30 predictors.

Once estimated, a model with \(p\) predictors, \(s\) interactions and at most \(K\) knots per predictor stores at most \(pK+sK^2\) function values. A prediction uses at most two values from each curve and four from each surface. These counts apply to the complete numerical data studied here. We did not compare inference times with unrestricted Kumo, which achieved the lowest mean test loss in both applications. In the simulation with prespecified pairs, refitting the coefficients to match unrestricted Kumo left much of the difference between the scores intact. Allowing more flexible curves and surfaces for the same predictors narrowed that difference (\aref{agreement}).

In model validation, an unexpected change in a prediction gives a reason to examine the terms that produced it. A reviewer can check how many observations support that part of a surface and whether the pattern persists across samples. If a score must increase with a predictor, the review must include every interaction involving it. Appendix~\ref{sec:attribution} gives an exact condition for monotonicity on a rectangular domain.

The product reference gives the latitude curve a common distribution of longitudes, including locations with few observations. A projection under the observed joint distribution avoids some of this extrapolation but generally loses the variance decomposition of Theorem~\ref{prop:unique} (\aref{grid}). In the two-predictor experiment at \(\rho=0.99\), errors in the two curves offset one another in every sample. Low prediction error under strong dependence gave little indication of how far the individual curves were from their targets. The value of an interpretable model in this setting is that a reviewer can examine each curve and question the reliance the model places on it.

\clearpage
\appendix
\numberwithin{equation}{section}

\section{Functional ANOVA and interpretation}\label{sec:anova}

\subsection{Centering of interpolated functions}\label{sec:grid}
Let \(\phi_j(x_j)\) be the column vector of linear interpolation weights for \(x_j\). Its entries are nonnegative and sum to one, and at most two are nonzero. A constant predictor has a single knot. With \(\one\) denoting a vector of ones, define
\[
 u_j=\E_{Q_j}\phi_j,\qquad B_j=I-\one u_j^\top,\qquad
 \Gamma_j=\E_{Q_j}[\phi_j\phi_j^\top].
\]
With the empirical reference, \(u_j\) is the mean of the interpolation weights over the context observations. The matrix \(\Gamma_j\) contains their second moments.

\begin{prop}[Purification commutes with interpolation]\label{prop:grid}
For a raw vector \(h\) or a matrix \(H\), the purified interpolants are
\begin{equation}\label{eq:grid}
 \phi_j^\top B_jh,\qquad \phi_j^\top B_jH B_k^\top\phi_k.
\end{equation}
Their respective variances under \(Q\) are \(a^\top \Gamma_j a\) and \(\tr(T^\top \Gamma_j T \Gamma_k)\), where \(a=B_jh\) and \(T=B_j H B_k^\top\).
\end{prop}
\begin{proof}
Since \(\phi_j^\top\one=1\), we have \(\phi_j^\top B_j=\phi_j^\top-u_j^\top\). Expanding the resulting bilinear form gives \eqref{eq:pure}. The identity \(u_j^\top B_j=0\) gives zero marginal means even when the other coordinate lies between knots. For a curve, integrating the square gives \(a^\top \Gamma_j a\). For a surface, integration of the square over \(j\) gives \(\phi_k^\top T^\top \Gamma_j T\phi_k\). Integration over \(k\) then gives the trace.
\end{proof}

The zero means persist through dimension reduction, coefficient estimation and residual updates. We checked them in all 46 selected models (\aref{fitchecks}). A nonlinear transformation may require another projection. For example, the square of a nonzero centered curve has positive mean.

For an existing surface \(h\), the identity
\[
 h=C_{\{j,k\}}h+(M_kh-M_jM_kh)+(M_jh-M_jM_kh)+M_jM_kh
\]
preserves the fitted score if we transfer the last three terms to the main effects for \(j\) and \(k\) and to the intercept, respectively. Projecting before estimation, as in \sref{fit}, discards these three terms from the candidate surface.

\paragraph{Joint reference distributions.}
Let \(P_{jk}\) be the joint distribution of \(X_j,X_k\). In \(L^2(P_{jk})\), let \(\mathcal L_{jk}\) be the closed span of constants and square-integrable functions of either coordinate alone. Subtracting the orthogonal projection of \(h\) onto \(\mathcal L_{jk}\) leaves an interaction with conditional mean zero given either coordinate. In a finite basis, weighted least squares gives a residual orthogonal to the fitted columns. A ridge penalty generally weakens this orthogonality.

The projection determines the interaction only up to sets of \(P_{jk}\)-measure zero. Distinct interactions can still have nonzero covariance, so the variance identity in Theorem~\ref{prop:unique} need not hold. Hooker \cite{hooker} and Chastaing et al.\ \cite{chastaing} give further results for dependent predictors.

\subsection{Shapley allocations and monotonicity}\label{sec:attribution}

For a subset \(B\) of the predictors, define two games under the product reference \(Q\). The first allocates the score at \(x\), and the second allocates the variance of the score \cite{hiabu,owen}. Their values are
\[
 v_x(B)=\int F(x_B,z_{-B})\,dQ_{-B}(z_{-B}),\qquad
 w(B)=\Var_Q\{\E_Q[F(X)\mid X_B]\}.
\]
The baselines are \(v_x(\varnothing)=b\) and \(w(\varnothing)=0\). In each game the Shapley value of \(j\) is its mean marginal contribution over all orderings of the predictors.

\begin{prop}[Local and global Shapley allocations]\label{prop:shapley}
For the purified interpolants in Proposition~\ref{prop:grid}, the Shapley value of \(j\) in \(v_x\) is \(\Phi_j(x)\) in \eqref{eq:shapley}. In \(w\) its value is
\[
 V_j+\tfrac12\sum_{k\in N(j)}V_{jk}=\Cov_Q\{\Phi_j(X),F(X)\}.
\]
Dividing by \(V_F>0\) gives the Shapley effect in \eqref{eq:globalshapley}.
\end{prop}
\begin{proof}
Averaging over the missing predictors removes every component involving at least one of them. Orthogonality then gives
\[
 v_x(B)=b+\sum_{\varnothing\ne A\subseteq B}f_A(x_A),
 \qquad w(B)=\sum_{\varnothing\ne A\subseteq B}V_A,
\]
with omitted terms set to zero. In either sum a term enters when the last member of \(A\) appears in the ordering. Each member is last with probability \(1/|A|\). Thus a main effect belongs entirely to its predictor and a pair contributes half to each. Applying Theorem~\ref{prop:unique} to the covariance of \eqref{eq:shapley} with \eqref{eq:score} gives the same variance allocation, since only products of matching components survive.
\end{proof}

Squaring the local attribution and averaging gives \(\E_Q[\Phi_j(X)^2]=V_j+\tfrac14\sum_{k\in N(j)}V_{jk}\). This counts only a quarter of each interaction variance for each predictor. Mean absolute Shapley values also summarize local contributions but have the units of the score.

All identities use the product reference. Conditioning missing predictors on observed ones under a dependent joint law generally gives different allocations. For binary outcomes the formulas apply to log odds. If a scorecard uses \(S=a-cF\), its baseline is \(a-cb\) and each contribution is \(-c\Phi_j\). The allocations describe the fitted model and have no causal interpretation.

\paragraph{Partial differences.}
Write \(\Delta_j h\) for the difference in \(h\) when we change \(x_j\) and keep every other coordinate fixed. Subtracting the scores gives \(\Delta_j F=\Delta_j f_j+\sum_{k\in N(j)}\Delta_j f_{jk}\). Each surface enters in full, as in Table~\ref{tab:latitude}.

\begin{prop}[Monotonicity on a rectangular domain]
Let \(\Delta_l\) denote the forward difference between consecutive knots \(l,l+1\) of \(j\). Let \(a_j,T_{jk}\) be the final scalar tables. The score is nondecreasing in \(j\) over the full product grid and its interpolated rectangle if and only if, for every interval \(l\),
\[
 \Delta_l a_j+\sum_{k\in N(j)}\min_r\{\Delta_l T_{jk}(\cdot,r)\}\ge0.
\]
\end{prop}
\begin{proof}
Within interval \(l\) the score is linear in \(x_j\). Each partner's contribution to the endpoint difference is piecewise linear in that partner, so its minimum occurs at a knot. Each partner can attain its minimum independently on a rectangle. Thus the displayed sum is the smallest possible endpoint difference.
\end{proof}
With restrictions on feasible combinations, the condition remains sufficient. The logistic link preserves the ordering. A decreasing score transformation reverses it.

\subsection{Marginal regression and component recovery}\label{sec:oracle}
Let \(g(x)=\E_P[Y\mid X=x]\), assume \(\E_P Y^2<\infty\), and first suppose \(P_X=Q\) is a product distribution. For \(A\subseteq[p]=\{1,\ldots,p\}\), let \(m_A=\E_P[Y\mid X_A]\) with \(m_\varnothing=\E_PY\). Write \(\norm h_\Pi^2=\int h^2\,d\Pi\).

\begin{prop}[Marginal projection]\label{prop:oracle}
The fANOVA component of \(g\) for \(A\) is
\[
 g_A=C_A m_A=\sum_{B\subseteq A}(-1)^{|A|-|B|}m_B.
\]
For a set \(\mathcal S\) of nonempty subsets, let \(F=b+\sum_{A\in\mathcal S} C_A h_A\) with square-integrable \(h_A(x_A)\). Then
\begin{align}
 \norm{g-F}_Q^2
 &= (g_\varnothing-b)^2+\sum_{A\in\mathcal S}\norm{g_A-C_A h_A}_Q^2
      +\sum_{A\notin\mathcal S,\, A\ne\varnothing}\norm{g_A}_Q^2 \label{eq:error}\\
 &\le (g_\varnothing-b)^2+\sum_{A\in\mathcal S}\norm{m_A-h_A}_Q^2
      +\sum_{A\notin\mathcal S,\, A\ne\varnothing}\norm{g_A}_Q^2 .\nonumber
\end{align}
\end{prop}
\begin{proof}
Independence gives \(m_A=(\prod_{j\notin A}M_j)g\). Expand \(\prod_j[M_j+(I-M_j)]g\). The summand that uses \(I-M_j\) exactly for \(j\in A\) is \(C_A m_A\). Expanding these differences gives the alternating sum. Orthogonality as in Theorem~\ref{prop:unique} gives the equality. Each \(I-M_j\) is an orthogonal projection in \(L^2(Q)\). Applying the projections to \(m_A-h_A\) cannot increase its norm.
\end{proof}

The equality in \eqref{eq:error} holds for any specified target score in \(L^2(Q)\) decomposed under \(Q\), even if the actual inputs are dependent. This is the calculation in Table~\ref{tab:error}, with the known log odds as target for classification. To obtain the inequality from the observed conditional means, we used \(P_X=Q\). The product of the empirical context marginals generally differs from \(P_X\).

For example, with independent fair signs and event probability \(\sigma(aX_1X_2)\), both marginal probabilities equal \(1/2\) for every \(a\). The conditional log odds given both predictors are entirely due to the interaction. The expansion applies directly to the log odds as a target function, whereas the regression of the binary response on each predictor estimates its marginal probability.

\section{Properties of the joint estimator}\label{sec:joint}

\subsection{Additive kernel representation}\label{sec:dictionary}
For a prespecified dictionary, fix the context and scales \(s_A>0\). Let \(\psi_A=h_A/s_A\). Concatenating these feature vectors gives the kernel
\begin{equation}\label{eq:kernel}
 k(x,x')=\sum_A\psi_A(x_A)^\top\psi_A(x'_A).
\end{equation}
Each term is an inner product and hence defines a positive semidefinite kernel. A linear combination of kernel sections preserves the same main effects and interaction structure. A nonlinear transformation of a purified pair can reintroduce main effects, in which case its feature map requires a fresh projection.

Fix \(\lambda>0\). Let \(Z\) contain the centered \(z_A\) from \sref{fit} on \(V\), \(P_m=\one\one^\top/m\), \(W=[\one,Z]\) and \(\Lambda=\operatorname{diag}(0,I)\). Write \(K_c=ZZ^\top\), the Gram matrix of \eqref{eq:kernel} centered on \(V\). For half squared error,
\begin{align}
 G&=W^\top W+m\lambda\Lambda,\qquad
 \widehat\theta=G^{-1}W^\top y_V,\label{eq:ridge}\\
 \widehat y_V&=\big[P_m+K_c(K_c+m\lambda I)^{-1}\big]y_V.\label{eq:hat}
\end{align}
The first identity follows from the normal equations. The second uses \(\one^\top Z=0\) and \(Z(Z^\top Z+m\lambda I)^{-1}=(K_c+m\lambda I)^{-1}Z\). For logistic loss \(\ell(y,z)=\log(1+e^z)-yz\), a finite solution exists if both classes occur in \(V\). On any sublevel set of the objective, the ridge penalty bounds the slopes. With bounded slopes, the presence of both classes bounds the intercept. The penalty gives strict curvature in every direction that changes the slopes, and the loss gives strict curvature in the intercept alone. Hence the solution is unique.

\begin{prop}[Population ridge comparison]\label{prop:ridge}
Fix the square-integrable vector \(z\) and its scales. Assume \(\E Y^2<\infty\) and write \(g=\E[Y\mid X]\). Let \(F_\lambda\) minimize \(\E[(Y-F)^2]/2+\lambda\norm w_2^2/2\) over \(F=\alpha+z^\top w\). For every \(F_*=\alpha_*+z^\top w_*\),
\[
 \norm{F_\lambda-g}_{P_X}^2\le\norm{F_*-g}_{P_X}^2+\lambda\norm{w_*}_2^2 .
\]
\end{prop}
\begin{proof}
For each candidate, expected squared error is its squared distance to \(g\) plus \(\E[\Var(Y\mid X)]\). Compare the two penalized objectives, cancel the noise term and drop the nonnegative penalty of the minimizer.
\end{proof}

Suppose the target consists entirely of the allowed terms, the intercept is matched, and the termwise approximation errors have norms \(e_A\) under \(P_X\). The triangle inequality bounds the squared approximation error by \((\sum_A e_A)^2\). When \(P_X=Q\) and each error is pure, the squared error is \(\sum_A e_A^2\). Neither bound guarantees that the proposed Kumo functions contain a good approximation.

\subsection{Estimation error and interaction selection}\label{sec:stability}
Let \(h\) concatenate the purified functions in their original units, and write \(\Sigma=\Cov(h)\) and \(c=\Cov(h,Y)\) under \(P\). Let \(D_s\) be block diagonal with blocks \(s_A I\), where \(s_A\) now denotes the population scale. For a coefficient vector \(\beta\) in the original units, the penalty is \(\lambda\beta^\top D_s^2\beta/2\). Hats denote sample quantities computed with divisor \(m\).

\begin{prop}[Ridge stability]\label{prop:stable}
Let \(\beta=(\Sigma+\lambda D_s^2)^{-1}c\) and \(\widehat\beta=(\widehat\Sigma+\lambda\widehat D_s^2)^{-1}\widehat c\). Assume positive block scales and \(\lambda>0\). Then
\begin{align*}
 \lambda\min_A\widehat s_A^2\,\norm{\widehat\beta-\beta}_2
 &\le \norm{\widehat c-c}_2\\
 &\quad+\big(\norm{\widehat\Sigma-\Sigma}_{\op}
   +\lambda\norm{\widehat D_s^2-D_s^2}_{\op}\big)\norm{\beta}_2 .
\end{align*}
\end{prop}
\begin{proof}
Subtracting the normal equations gives
\[
 (\widehat\Sigma+\lambda\widehat D_s^2)(\widehat\beta-\beta)
 =\widehat c-c-
 \big[\widehat\Sigma-\Sigma+\lambda(\widehat D_s^2-D_s^2)\big]\beta .
\]
The smallest eigenvalue of the matrix on the left is at least \(\lambda\min_A\widehat s_A^2\). The triangle inequality gives the bound.
\end{proof}
With the same standardized units in both fits, \(D_s=\widehat D_s=I\). Express both intercepts with population-centered predictors and denote their difference by \(\Delta b\). The squared prediction difference is \((\Delta b)^2+(\widehat\beta-\beta)^\top\Sigma(\widehat\beta-\beta)\).

\paragraph{Selection over a finite family.}
Conditional on \(D\), take a fixed finite dictionary and a fitting sample independent of the dictionary. Assume the fitting observations are i.i.d. and have finite second moments. Sample means and covariances converge almost surely. If the population scales exceed the exclusion threshold, Proposition~\ref{prop:stable} gives consistency of the estimated coefficients for the population ridge solution at fixed \(\lambda>0\).

The ranking in \sref{selection} depends on the fitting responses. Suppose that conditional on \(D\) and fixed seeds, all possible lists of functions form a finite family. Let \(r\) index the combinations of lists and penalty values on a finite grid. If the preceding conditions hold for every \(r\), then for any selected index \(\widehat r\),
\[
 \norm{\widehat F_{\widehat r}-F_{\lambda_{\widehat r},\widehat r}}_{P_X}
 \le \max_r \norm{\widehat F_r-F_{\lambda_r,r}}_{P_X}
 \longrightarrow 0\quad\text{almost surely}.
\]
The maximum converges because the family is finite. The comparison is with the population ridge fit for the selected list. This argument does not address correct selection, a growing search or adaptive residual fits. In \aref{fitchecks} we vary the sample size for fixed dictionaries.

\subsection{Approximation of an unrestricted predictor}\label{sec:gap}
Let \(g_{\rm full}\) denote the unrestricted Kumo score, fitted without the evaluation sample. For binary responses, use clipped log odds. Fix \(\Pi=P_X\) or \(Q\) and assume all scores belong to \(L^2(\Pi)\). Let \(\mathcal M\) be the closed linear span of the allowed component functions and constants. Let \(\mathcal D\subseteq\mathcal M\) be the span of the available tables and the intercept. For boosting we condition on the realized correction tables.

\begin{prop}[Orthogonal decomposition of approximation error]\label{prop:gap}
For \(F\in\mathcal D\), write \(g_M=P_{\mathcal M}g_{\rm full}\) and \(g_D=P_{\mathcal D}g_{\rm full}\). Under the same query distribution throughout,
\begin{equation}\label{eq:gap}
 \norm{g_{\rm full}-F}_\Pi^2=
 \underbrace{\norm{g_{\rm full}-g_M}_\Pi^2}_{\text{excluded structure}}+
 \underbrace{\norm{g_M-g_D}_\Pi^2}_{\text{limited dictionary}}+
 \underbrace{\norm{g_D-F}_\Pi^2}_{\text{fitted weights}} .
\end{equation}
\end{prop}
\begin{proof}
The first residual is orthogonal to \(\mathcal M\). The second belongs to \(\mathcal M\) and is orthogonal to \(\mathcal D\). The last belongs to \(\mathcal D\). Add the residuals and expand the squared norm.
\end{proof}
Under \(Q\), the first term equals the sum of the omitted fANOVA variances if \(\mathcal M\) includes all pure functions of the allowed subsets and the intercept. Under \(P_X\), the projection must account for dependence. A numerical approximation to \(\mathcal M\) must contain the dictionary for the spaces to remain nested. We compute these distances on a finite set of query rows in \aref{agreement}.

In regression let \(g\) denote the true conditional mean. Direct expansion gives
\[
 \norm{F-g}_{P_X}^2-\norm{g_{\rm full}-g}_{P_X}^2
 =\norm{F-g_{\rm full}}_{P_X}^2+
 2\ip{F-g_{\rm full}}{g_{\rm full}-g}_{P_X}.
\]
A restricted model can improve on a larger model by correcting some of its errors. Agreement alone places no upper bound on their common prediction error.

\subsection{Spectral shrinkage under a Gaussian prior}
For an example in which the effect of the prior is explicit, consider a zero-mean Gaussian process with Gram matrix \(K_0\) and independent Gaussian noise of variance \(\sigma^2>0\). Conditioning the joint Gaussian vector gives the mean \(K_0(K_0+\sigma^2 I)^{-1}y\) on the design. Each eigenmode with eigenvalue \(\lambda_l\) has gain \(\lambda_l/(\lambda_l+\sigma^2)\). A prior can therefore favor some directions over others \cite{multitask}.

This example makes no distributional assumption about Kumo. Even for a smooth curve, sensitivity to changes in labels can be high. On a regular grid of spacing \(h\), curvature can be measured by \(h\sum_l[(f_{l+1}-2f_l+f_{l-1})/h^2]^2\). Label sensitivity instead measures gains such as \(\norm{J_jv}_2/\norm v_2\). A comparison with a spline or a kernel alone cannot attribute either difference to pretraining.

\section{Backfitting and response sensitivity}\label{sec:back}

\subsection{Convergence of the two residual updates}

The update in \sref{boost} adds a scaled correction. The experiment in \sref{dependence} replaces one curve at a time. We first give a sufficient condition for convergence of simultaneous replacement with exact conditional means. We then state the additional assumptions needed to infer stationarity from the boosting bound.\label{sec:population}
\paragraph{Backfitting with exact conditional means.}
Let \(\mathcal H_j\) be the closed subspace of centered square-integrable functions of \(X_j\) under the observed distribution. Write \(P_j\) for its orthogonal projector, and \(g=\E[Y\mid X]\). The ideal simultaneous update for main effects is
\[
 \mathcal B_j(f)=P_j\left(g-\E Y-\sum_{k\ne j} f_k\right).
\]
Define the maximal correlation \(\gamma_{jk}=\norm{P_j|_{\mathcal H_k}}_{\op}\), and \(\gamma=\max_j\sum_{k\ne j}\gamma_{jk}\). Use the block norm \(\norm f_{\max}=\max_j\norm{f_j}_{P_X}\).

\begin{theorem}[A sufficient condition for contraction]\label{prop:contraction}
If \(\gamma<1\), the ideal update has a unique fixed point \(f^*\), which minimizes additive squared risk with intercept \(\E Y\). If approximate updates stay in these spaces and \(\norm{f^{t+1}-\mathcal B(f^t)}_{\max}\le\delta_t\), then
\[
 \norm{f^t-f^*}_{\max}\le\gamma^t\norm{f^0-f^*}_{\max}
 +\sum_{s=0}^{t-1}\gamma^{t-1-s}\delta_s .
\]
\end{theorem}
\begin{proof}
The difference in block \(j\) between two ideal updates is \(-\sum_{k\ne j}P_j(f_k-\widetilde f_k)\). Bound each summand by \(\gamma_{jk}\norm{f_k-\widetilde f_k}_{P_X}\) and take the maximum. The finite product of closed spaces is complete, so the contraction theorem applies. The fixed-point residual is orthogonal to every component space and hence to their sum. This proves optimality. Iterate the one-step bound \(\delta_t+\gamma\norm{f^t-f^*}_{\max}\).
\end{proof}
If \(\delta_t\le\delta\), the limiting upper bound is \(\delta/(1-\gamma)\). As \(\gamma\) approaches one, a small approximation error at each update can accumulate. We have no uniform bound on \(\delta_t\) for Kumo. The condition \(\gamma<1\) is sufficient and can fail even when cyclic backfitting converges.

\paragraph{Boosting on a fixed sample.}
Consider a variant of \sref{boost} with a fixed finite-dimensional subspace \(H\) of score vectors centered on \(V\). At each step we center the proposed direction on \(V\), absorb its mean into the intercept and optimize the intercept exactly after the update. Assume finite intercept optima, a loss bounded below, a fixed \(0<\nu\le 1\) and directions \(d_t\in H\) satisfying, at every nonstationary step,
\[
 \frac{|\ip{r_t}{d_t}_m|}{\norm{d_t}_m}\ge c\norm{P_Hr_t}_m\quad(c>0).
\]
By Proposition~\ref{prop:step}, summing the decreases gives \(\sum_t\norm{P_Hr_t}_m^2<\infty\). Thus the projected gradient tends to zero. The intercept gradient vanishes after its update. For smooth convex loss any finite limit point minimizes loss over this affine space. Our implementation uses the original reference-centered directions, refits the intercept and stops after finitely many passes. For those fits, only the bound for a single step applies. We report the observed decreases in \aref{known}.

\subsection{Equivalent smoother for linear backfitting}\label{sec:equivalent}
Fix \(n\) design rows, grids, preprocessing, context choices, seed and update order. The response vector is \(y\), \(P_0=\one\one^\top/n\), \(C=I-P_0\), \(y_c=Cy\), and \(\mathcal V=\one^\perp\). In this appendix we center each fitted curve on these same rows and use their mean response as intercept. The map \(T_j:\mathcal V\to\mathcal V\) includes all label transformations, interpolation and centering. At a solution,
\begin{equation}\label{eq:fixedpoint}
 f_j=T_j\left(y_c-\sum_{k\ne j} f_k\right).
\end{equation}
For a linear map \(T_j(r)=L_jr\), stack the \(f_j\)'s and let \(R=[I\ \cdots\ I]\) add them. The equations are
\[
 \underbrace{\begin{bmatrix}
 I&L_1&\cdots&L_1\\ L_2&I&\cdots&L_2\\
 \vdots&\vdots&\ddots&\vdots\\ L_p&L_p&\cdots&I
 \end{bmatrix}}_{\A} f
 =
 \underbrace{\begin{bmatrix} L_1\\L_2\\\vdots\\L_p\end{bmatrix}}_{\Smat}y_c.
\]
\begin{theorem}[Equivalent smoother]\label{prop:equivalent}
If \(\A\) is nonsingular on \(\mathcal V^p\), write \(E_j\) for the selector of block \(j\). Then
\[
 f_j=H_j y_c,\qquad H_j=E_j\A^{-1}\Smat,\qquad
 \widehat y=Hy,\qquad H=P_0+R\A^{-1}\Smat C.
\]
For fixed centered offsets \(T_j(r)=d_j+L_jr\), add \(\A^{-1}d\) to the stacked solution and \(R\A^{-1}d\) to the prediction. Its derivative is still \(H\).
\end{theorem}
\begin{proof}
Move the other curves to the left of each linear equation. Solve the displayed system with any offsets added to its right side. Apply \(E_j\) or \(R\), then restore the intercept for the total score.
\end{proof}

\paragraph{Residual representation.}
In the linear case let \(e=y_c-Rf\). Then \((I-L_j)f_j=L_je\). When the inverses exist on \(\mathcal V\), write \(K_j=(I-L_j)^{-1}L_j\) and \(K=\sum_jK_j\). Substituting \(f_j=K_je\) gives
\[
 e=(I+K)^{-1}y_c,\qquad Rf=K(I+K)^{-1}y_c .
\]
If each \(L_j\) is symmetric with eigenvalues in \([0,1)\), the \(K_j\) are positive semidefinite and the combined shrinkage factors are \(k/(1+k)\) for eigenvalues \(k\) of \(K\). A projection with eigenvalue one prevents this reduction. Kumo need not have these spectral properties.

The sample centering in \eqref{eq:fixedpoint} matters. A surface centered under \(Q\) can have a nonzero mean on the observed rows. To use these equations one must center the evaluated column on those rows and adjust the intercept on export, or include an intercept equation.

\subsection{Convergence and identifiability}\label{sec:convergence}
Put \(B=I-\A\) and split \(B=L+U\) into its strictly lower and upper block parts for a chosen order. For a fixed linear system, the error from a fixed point evolves by multiplication with one of the following matrices.
\begin{center}
\begin{tabular}{@{}ll@{}}
\toprule
Update & Error matrix\\
\midrule
Simultaneous replacement & \(B\)\\
Cyclic replacement & \((I-L)^{-1}U\)\\
Simultaneous replacement with damping \(0<\alpha\le1\) & \((1-\alpha)I+\alpha B\)\\
\bottomrule
\end{tabular}
\end{center}
A cyclic sweep satisfies \((I-L)f^{t+1}=\Smat y_c+Uf^t\). Subtracting the fixed point equation yields the second error matrix. In finite dimensions, convergence to the same fixed point from every starting value is equivalent to powers of the error matrix tending to zero. By the Jordan form this holds exactly when the spectral radius is below one. For simultaneous damping the condition is \(\max_{\xi\in\operatorname{spec}(B)}|1-\alpha+\alpha\xi|<1\). Invertibility of \(\A\) guarantees a unique solution but does not imply convergence. Even if the spectral radius is below one, a nonnormal error matrix can amplify errors in early sweeps.

\paragraph{Perturbation bounds.}
For any numerical solution \(\widetilde f\), its residual \(q=\Smat y_c-\A\widetilde f\) gives \(f-\widetilde f=\A^{-1}q\). For a different system with matrices \(\A+\Delta_A,\Smat+\Delta_S\), let \(\widehat f\) denote its exact solution. If \(\norm{\A^{-1}\Delta_A}_{\op}<1\), then
\[
 \norm{\widehat f-f}_2\le
 \frac{\norm{\A^{-1}}_{\op}}
      {1-\norm{\A^{-1}\Delta_A}_{\op}}
 \left(\norm{\Delta_S y_c}_2+\norm{\Delta_A f}_2\right).
\]
Subtract the equations and expand \((I+\A^{-1}\Delta_A)^{-1}\) as a Neumann series. This bound concerns the chosen equations and units. Whether observations distinguish two effects depends on the feature spaces.

\begin{prop}[Concurvity on the observed design]\label{prop:rank}
Suppose \(L_j=U_jU_j^\top\) projects onto a centered feature space with orthonormal basis \(U_j\). Put \(U_*=[U_1\ \cdots\ U_p]\). A unique allocation to curves exists exactly when \(U_*\) has full column rank. The centered fitted sum always equals \(U_*U_*^+y_c\), with \(+\) denoting the Moore--Penrose inverse.
\end{prop}
\begin{proof}
Write \(f_j=U_j a_j\). Left multiply each residual equation by \(U_j^\top\) and stack to get \(U_*^\top U_* a=U_*^\top y_c\). These are the least squares normal equations. Their solution is unique exactly at full column rank, and all solutions give the same projection.
\end{proof}
If two spaces share a vector \(v\), adding \(v\) to one curve and subtracting it from the other leaves their sum unchanged. Even when \(\A\) is invertible, the responses can have much greater influence on the separate curves, measured by \(\norm{\A^{-1}\Smat C}_{\op}\), than on their sum, measured by \(\norm{R\A^{-1}\Smat C}_{\op}\). Theorem~\ref{prop:unique} concerns a score specified over the reference distribution. The rank calculation concerns only its values on the observed design.

\newpage
\subsection{Local derivatives of the fitted functions}\label{sec:influence}
Define \(\Psi_j(f,y)=f_j-T_j(Cy-\sum_{k\ne j}f_k)\) using the full deterministic map of \eqref{eq:fixedpoint}. This includes any label normalization. Denote the residual at a solution by \(r_j^*\) and put \(J_j=D_rT_j(r_j^*)\). Replace \(L_j\) by \(J_j\) in the block matrices of \aref{equivalent} to obtain \(\A_J,\J\).

\begin{theorem}[Local equivalent smoother]\label{prop:implicit}
If each \(T_j\) is continuously differentiable near its partial residual and \(\A_J\) is nonsingular on \(\mathcal V^p\), a locally unique differentiable branch passes through the solution. On this branch,
\[
 D_y f=\A_J^{-1}\J C,\qquad D_y\widehat y=P_0+R\A_J^{-1}\J C.
\]
\end{theorem}
\begin{proof}
The partial derivatives are \(D_f\Psi=\A_J\) and \(D_y\Psi=-\J C\). The implicit function theorem gives the first derivative. Differentiate the sum and its intercept for the second.
\end{proof}
The local approximation is \(T_j(r_j^*+u)=T_j(r_j^*)+J_ju+o(\norm u)\). It retains the fitted value at the point of expansion. The iteration matrices in \aref{convergence} with these Jacobians give derivatives of the update maps at the solution. A spectral radius below one implies local attraction. Equality to one leaves the question open.

For a fixed number of simultaneous sweeps starting independently of \(y\), define \(\J_t,\A_{J,t}\) at the current residuals. The chain rule gives
\[
 D_y f^{t+1}=\J_t C+(I-\A_{J,t})D_y f^t,\qquad D_y f^0=0.
\]
For cyclic replacement differentiate each visit in order using already updated blocks. Changes in stopping time or pair selection can interrupt differentiability. We compare the derivative with direct refits of converged models in \aref{checks}. The formula does not cover finite boosting runs.

\paragraph{Local sensitivity of the joint ridge fit.}
For \eqref{eq:ridge}, hold the penalty, retained columns and \(y_V\) fixed. Suppose \(W\) and the design \(W_*\) at new rows, including all transformations and scales, vary differentiably along a context-label perturbation. Denote derivatives by dots and let \(e=y_V-W\widehat\theta\). Then
\begin{align*}
 G\dot\theta&=\dot W^\top e-W^\top\dot W\widehat\theta,\\
 \dot F_*&=\underbrace{\dot W_*\widehat\theta}_{\text{change in tables}}
     +\underbrace{W_*\dot\theta}_{\text{change in weights}} .
\end{align*}
Differentiate \(G\widehat\theta=W^\top y_V\) and collect terms. Changing only \(y_V\) at fixed tables instead gives \(W_*G^{-1}W^\top\). When channels are selected by singular value decomposition, this calculation requires a differentiable representation along the perturbation. We checked this calculation at fixed penalty for scalar tables (\aref{fitchecks}). It excludes switches in the selected subspace.

\newpage
\subsection{Degrees of freedom and conditional risk}\label{sec:risk}
On a fixed design let \(y=\mu+\epsilon\), with mean-zero errors of covariance \(\sigma^2I\), and fix the affine rule \(\widehat y=Hy+d\). Its effective degrees of freedom are
\[
 \operatorname{df}=\tr H
 =1+\tr(R\A^{-1}\Smat C)=1+\sum_j\tr(H_jC)
\]
for the nonsingular system in Theorem~\ref{prop:equivalent}. The individual traces can have either sign. Adding the traces of the uncoupled \(L_j\)'s ignores feedback. In Proposition~\ref{prop:rank} the fitted sum instead gives \(1+\operatorname{rank}(U_*)\) degrees of freedom even when the separate components are ambiguous.

Expanding the squared error and using the covariance assumption gives
\begin{equation}\label{eq:risk}
 \frac1n\E\norm{\widehat y-\mu}_2^2=
 \frac1n\norm{(H-I)\mu+d}_2^2+
 \frac{\sigma^2}{n}\norm H_F^2 .
\end{equation}
For independent replicate responses with the same mean and covariance at this design, expected mean squared prediction error exceeds expected training error by \(2\sigma^2\tr(H)/n\). The variance in \eqref{eq:risk} depends on \(\norm H_F^2\). The cross-covariance of the fitted component vectors \(j,k\) is \(\sigma^2 H_j C H_k^\top\), so the variance of the sum must include these cross terms.

\paragraph{Conditional degrees of freedom.}
If the dictionary, penalty and pair list are fixed in advance, \eqref{eq:hat} gives \(1+\tr[K_c(K_c+m\lambda I)^{-1}]\) degrees of freedom with respect to the responses in \(V\). When the pair list depends on those responses, this trace describes only the derivative with the list held fixed. It also omits the sensitivity to context responses derived in \aref{influence}. A derivative mapping context responses to test predictions is generally rectangular.

For a differentiable nonlinear fitted vector let \(d_{\rm loc}(y)=\tr(D_y\widehat y)\). With independent Gaussian errors and the weak differentiability and integrability conditions for Stein's identity \cite{stein,ye},
\[
 \E d_{\rm loc}(y)=\sigma^{-2}\sum_i\Cov(\widehat y_i,Y_i),\qquad
 \E\big[\norm{y-\widehat y}_2^2+2\sigma^2d_{\rm loc}(y)-n\sigma^2\big]
 =\E\norm{\widehat y-\mu}_2^2 .
\]
A derivative on one selected branch need not account for jumps between branches. We make no such risk claim for binary labels or the complete selection procedure.

\paragraph{Directional derivatives.}
For a response perturbation \(v\), solving \(\A_J u=\J Cv\) gives \(D_y\widehat y\,v=P_0v+Ru\). Symmetric finite differences with a fixed grid and seed approximate the required Jacobian products. For independent fair signs \(v_i\) and any fixed square matrix \(H\), \(\E[v^\top H v]=\tr H\) because \(\E[vv^\top]=I\) \cite{hutch}. If \(H\one=\one\), centering the signs reduces the expected trace estimate by one. Approximate solves and finite differences introduce additional numerical error. We checked the linear risk calculation in \aref{linearcheck} and computed the full Kumo derivative matrices in \aref{checks}.

\clearpage
\section{Experimental methods and additional results}\label{sec:experiments}

\subsection{Sampling and computation}\label{sec:design}
We estimated the signal scale and binary intercept on a separate sample of 200,000 rows. Conditional on the inputs the binary outcomes were independent Bernoulli draws.

The main simulations used replicate indices \(i=20,\ldots,29\), reserving \(0,\ldots,19\) for the experiment with prespecified pairs. For each \(i\), the generator with seed \(20261219+20000+i\) produced 20,500 observations. The first 500 formed the development sample and the next 1,024 formed the test sample. The development split and the randomized singular value decomposition both used seed \(i\). The applications used indices 20 through 22. We stratified the binary samples by outcome.

To compare functions under the empirical product, we decomposed every true product \(v(x_j)w(x_k)\) into the interaction \((v-\bar v)(w-\bar w)\), two curves \((v-\bar v)\bar w\) and \(\bar v(w-\bar w)\), and the intercept increment \(\bar v\bar w\). The averages use the context columns. We included the signal scale and binary intercept. Evaluating each surface on all \(250^2\) combinations then gives \eqref{eq:error} without constructing a six-dimensional grid.

\subsubsection{Estimators and software}
The proportions allocated to \(D,V,U\) were approximately 50\%, 30\% and 20\%. We selected \(\lambda\) from \(\{10^{-5},10^{-3},0.01,0.1,1\}\) by validation mean squared error or log loss and retained the selected fit without re-estimation. All Kumo fits used one estimator, weights v1.0.1, seed 20261219 and \texttt{structured-data-models} 0.2.1 through MoDeVa-TFM \cite{modeva}. Inference used 32-bit precision on an AMD Radeon 8060S. We verified the device and weight hashes.

The comparison methods used all development observations. The cubic spline model used five uniformly spaced knots per variable and standardized basis functions. The ridge penalty for regression and inverse regularization parameter for logistic regression were both 1. InterpretML's EBM used zero or three interactions, four outer bags and a maximum of 500 rounds. CatBoost ran for 200 iterations. Software versions were scikit-learn 1.9.1, interpret-core 0.7.8 and CatBoost 1.2.10. Tuning time was not matched across methods.

\subsubsection{Prespecified interactions}\label{sec:known}
We drew 20 samples per setting using the split sizes in Table~\ref{tab:split}, 32 knots and 20,000 test rows. The scalar ridge fits included either the main effects alone or both pairs \((4,5)\) and \((2,6)\) as well. The penalty grid was \(10^{-6},10^{-4},0.01,1,10\). For the Gaussian kernel we added 0.1 to the Gram diagonal and selected the bandwidth from 0.2, 0.4 and 0.8 by validation.

In the interaction regression, mean test squared error divided by development response variance averaged 0.5247 for scalar Kumo with main effects alone, 0.3863 with pairs, 0.3425 for kernel tables with pairs and 0.3378 for Kumo boosting with pairs. On the first 1,024 test rows, mean squared error in the original units was 0.3971 for full Kumo, 0.4170 for boosting and 0.4764 for scalar Kumo with pairs. All three used the same 250 context rows. The latter two used another 250 rows for fitting and validation.

Boosting made two passes over six curves in the additive settings and all eight terms in the interaction settings. Across 80 fits, all 800 regression and 320 binary updates reduced the fitting loss after intercept adjustment, consistent with Proposition~\ref{prop:step}.

\newpage

\subsection{Accuracy of the fitted tables and coefficients}\label{sec:fitchecks}
\paragraph{Interpolation and attribution.}
For the 46 models selected in the main simulations and applications, we independently reconstructed each test score from the stored tables using dense interpolation matrices. The largest absolute difference was less than \(1.5\times10^{-14}\). Averaging the curves and both margins of every surface over the context observations gave a maximum absolute mean below \(5\times10^{-15}\).

For the marked observation in Figure~\ref{fig:effects}, the intercept, main effects and interactions sum to \(0.150900-0.775931+0.569163=-0.055868\). In the first binary sample the corresponding score was \(-2.3453\), or a probability of \(0.0874\). Removing the interaction between \(X_4\) and \(X_5\) reduced the score by \(0.4182\) and the probability to \(0.0593\). The change on the probability scale depends on the other terms.

For Table~\ref{tab:importance} we also calculated the Shapley values by averaging marginal contributions over subsets, with the weights induced by uniform random orderings. Evaluating both games in \aref{attribution} for all 256 subsets of the eight housing predictors gave the same local values and variance allocations as Proposition~\ref{prop:shapley} to within \(10^{-14}\) in the original score and squared score units.

\paragraph{Sample size and coefficient estimation.}
In a supplementary experiment we held fixed the six scalar curves and two surfaces from each of the 20 interaction regressions in \aref{known}. For each dictionary we generated a new sample of 600 observations from the same regression and fitted ridge coefficients on the first 50, 150 and 600 rows. We recomputed the means and scales at each size, kept \(\lambda=0.01\) and used the same two pairs throughout. To approximate the population ridge target of \aref{stability}, we fitted the same dictionary to the noiseless conditional mean on 50,000 independent draws. We compared predictions on 10,000 further draws per dictionary. We used seed \(20261219+70000+i\) for sample \(i=0,\ldots,19\).

Mean squared distance to the reference fit fell from 0.1185 to 0.0281 and 0.0068 as the sample grew. It fell between 50 and 600 rows for all 20 dictionaries. The mean paired change was \(-0.1117\) with a 95\% \(t\) interval of \([-0.1456,-0.0779]\). Mean squared error against the true regression fell from 0.3125 to 0.2016. The reference fit itself had error 0.1947. More observations helped estimate the weights, but the fixed, penalized dictionary still left substantial error.

\paragraph{Changes in the context responses.}
In all three regression settings we perturbed the 250 context responses in one random unit direction per sample, using entries \(\pm1/\sqrt{250}\). We added and subtracted 0.01 times their standard deviation along this direction, rebuilt the scalar tables for both prespecified pairs and all main effects, and refitted the coefficients at the original penalty. We compared the two terms in the ridge derivative of \aref{influence} with the central difference of the refitted scores on 20,000 test rows.

Across 60 fits the median relative Euclidean error was 53.14\% when we held the coefficients fixed and 0.00235\% when we included their derivative. Refitting increased the predicted magnitude of the change in 55 fits. Both calculations used the same perturbed tables. The comparison checks how the coefficients respond to changes in those tables and cannot establish differentiability of Kumo.

\newpage
\subsection{Agreement with unrestricted Kumo}\label{sec:agreement}
We regressed unrestricted Kumo scores on the eight scalar tables and an intercept for each interaction sample in \aref{known}. We then added linear splines on the six predictors and their tensor products on the two prespecified pairs, with equally spaced knots on \([-1,1]\).

\begin{table}[htbp]
\centering\small
\caption{Mean squared difference from unrestricted Kumo on the same 1,024 query rows used for projection. The three terms in \eqref{eq:gap} use nested spaces and average over 20 samples.}\label{tab:agreement}
\begin{tabular}{@{}lrrrr@{}}
\toprule
Knots per axis & Residual after splines & Gain from splines & Gain from refitting & Total\\
\midrule
5 & 0.0364 & 0.1075 & 0.0699 & 0.2138\\
9 & 0.0272 & 0.1167 & 0.0699 & 0.2138\\
\bottomrule
\end{tabular}
\end{table}

Refitting the weights reduced the mean squared difference from 0.2138 to 0.1439. Adding splines with nine knots reduced it to 0.0272 (Table~\ref{tab:agreement}). This residual includes spline approximation error. It cannot isolate the contribution of omitted interactions. The reductions apply to the projection sample alone.

\subsection{Backfitting with linear smoothers}\label{sec:linearcheck}
We drew ten samples of size 50 at each \(\rho=0,0.5,0.9,0.99\) from the two-predictor regression in \sref{dependence}, with independent \(N(0,0.25)\) errors. We used Gaussian kernel ridge smoothers with bandwidth 0.35, diagonal addition 0.1 and 32 knots. For the direct solution on the centered subspace, \eqref{eq:risk} gave a mean risk of 0.04989. With 200 new noise vectors per design we obtained 0.05018. The trace gave 11.49 degrees of freedom and the covariance estimate gave 11.56 (Table~\ref{tab:control}).

The cyclic iteration matrix in \aref{convergence} had spectral radius below one in all 40 samples. The mean radius rose from 0.264 at \(\rho=0\) to 0.957 at \(\rho=0.99\). At the latter correlation only one fit in ten reached a relative equation residual of \(10^{-5}\) within 100 sweeps. Ignoring feedback gave 12.24 degrees of freedom at this correlation, compared with 10.03 for the coupled system.

\begin{table}[htbp]
\centering\small
\caption{Degrees of freedom and mean squared error for the direct kernel ridge solution. The separate traces include the intercept. The coupled trace and risk use the equivalent smoother. The simulation columns use 200 noise draws on each of ten designs per correlation.}\label{tab:control}
\begin{tabular}{@{}lrrrrr@{}}
\toprule
& \multicolumn{3}{c}{Degrees of freedom} & \multicolumn{2}{c}{Risk}\\
\cmidrule(lr){2-4}\cmidrule(lr){5-6}
\(\rho\) & Separate traces & Coupled trace & Simulation & Equation~\eqref{eq:risk} & Simulation\\
\midrule
0 & 12.35 & 12.13 & 12.11 & 0.05358 & 0.05347\\
0.5 & 12.32 & 12.05 & 12.15 & 0.05326 & 0.05372\\
0.9 & 12.32 & 11.75 & 11.87 & 0.05131 & 0.05177\\
0.99 & 12.24 & 10.03 & 10.11 & 0.04140 & 0.04175\\
\bottomrule
\end{tabular}
\end{table}

\newpage
\subsection{Backfitting with Kumo}\label{sec:checks}
\paragraph{Convergence criterion.}
For \sref{dependence}, we used the same response model and 32-knot grids as in \aref{linearcheck}. We initialized both curves at zero and updated them in turn. When the change in the stacked curves fell below the tolerance, we checked the residual of \eqref{eq:fixedpoint}. Both checks used the Euclidean norm divided by \(\max(\norm{Cy}_2,10^{-12})\), with tolerance \(10^{-5}\). We stopped when both checks passed or after 100 sweeps, at which point we classified fits by the equation residual. We retained the original estimates for all 63 fits that missed the tolerance. Four converged in a separate run with half steps.

\paragraph{Response perturbations.}
For each of the 237 converged fits we estimated the Jacobians in Theorem~\ref{prop:implicit} by symmetric finite differences on an orthonormal basis of \(\mathcal V\). The step was \(h=0.01s_y\), with \(s_y\) the sample standard deviation of the responses computed with divisor \(n\). We compared the implicit derivative with a direct calculation. For two random unit vectors \(v\) with entries \(\pm1/\sqrt n\), we refitted at \(y\pm hv\), starting from the original curves. Both refits converged for 472 of 474 directions.

We divided the norm of the discrepancy by the norm of the direct finite difference, with a denominator floor of \(10^{-12}\), and averaged over valid directions within each fit. Median relative errors were 2.16\% for the stacked curves and 1.66\% for the fitted score. Table~\ref{tab:perturb} shows how these errors varied with dependence. At \(\rho=0.95\) the median gain for the two curves considered separately was 10.12, compared with 3.77 for their sum.

\begin{table}[htbp]
\centering\small
\caption{Sensitivity of converged Kumo backfits to changes in the responses. The errors compare the implicit derivative with direct refits. The gains are the operator norms of \(D_y f\) and \(D_y\widehat y\) in Theorem~\ref{prop:implicit}. Each entry after the counts is a median over fits.}\label{tab:perturb}
\begin{tabular}{@{}lrrcrrrr@{}}
\toprule
& & & & \multicolumn{2}{c}{Relative error (\%)} & \multicolumn{2}{c}{Gain}\\
\cmidrule(lr){5-6}\cmidrule(lr){7-8}
\(\rho\)& Fits & Valid directions && Curves & Score & Curves & Score\\
\midrule
0     & 46 & 91/92 && 1.12 & 1.01 & 3.76 & 2.98\\
0.5   & 47 & 94/94 && 1.91 & 1.58 & 3.59 & 2.71\\
0.9   & 37 & 74/74 && 3.11 & 1.99 & 8.77 & 3.30\\
0.95  & 31 & 61/62 && 3.41 & 2.42 & 10.12 & 3.77\\
0.99  & 39 & 78/78 && 2.74 & 1.87 & 6.42 & 2.94\\
0.999 & 37 & 74/74 && 1.46 & 1.19 & 3.38 & 2.85\\
\bottomrule
\end{tabular}
\end{table}

In 24 fits we varied the step for estimating the component Jacobians while holding the direct refit step fixed. Reducing the former from \(0.01s_y\) to \(0.0001s_y\) increased the median score discrepancy from 2.11\% to 29.28\%. 

\paragraph{Sensitivity and component error.}
At \(\rho=0.99\) the rank correlation between \(\norm{D_y f}_{\op}\) and squared error in the curves was 0.021. The largest median gain for the curves occurred at \(\rho=0.95\). By \(\rho=0.999\) it had fallen below its value at independence, although Table~\ref{tab:shift} shows the largest mean error on independent inputs at this correlation. The derivative measures how much the curves change near a fitted solution. A curve can change very little and still be far from its target.

\clearpage
\begingroup
\small
\phantomsection

\endgroup
\end{document}